\documentclass[10pt,journal,compsoc]{IEEEtran}

\PassOptionsToPackage{hyphens}{url}
\usepackage[T1]{fontenc}
\usepackage[utf8]{inputenc}
\usepackage[numbers,sort&compress]{natbib}
\usepackage{microtype}
\usepackage{graphicx}
\usepackage{amsmath,amssymb}
\usepackage{bm}
\usepackage{booktabs}
\usepackage{array}
\usepackage{tabularx}
\usepackage{xcolor}
\usepackage{enumitem}
\setlist{nosep,leftmargin=*}
\usepackage{tikz}
\usetikzlibrary{arrows.meta,positioning,fit,shapes.geometric,shapes.misc,shadows,calc,backgrounds}

\definecolor{engTinta}{HTML}{14213D}  %
\definecolor{engCuerpo}{HTML}{3D4656} %
\definecolor{engRegla}{HTML}{8A93A3}  %
\definecolor{engNuevo}{HTML}{2F6F9F}  %
\definecolor{engPre}{HTML}{A68A5B}    %
\definecolor{engEstado}{HTML}{D08C2E} %

\newcommand{\cat}{{\scriptsize$[;]$}}

\tikzset{
  eng/.style={font=\small, >={Stealth[length=1.8mm]}, line width=0.5pt, color=engTinta, x=1cm, y=1cm},
  sinpartir/.style={execute at begin node={\hyphenpenalty=10000\exhyphenpenalty=10000}},
  cN/.style={fill=engNuevo!18}, cP/.style={fill=engPre!20}, cE/.style={fill=engEstado!24}, cG/.style={fill=black!7},
  bloque/.style={draw=engTinta, rounded corners=3pt, align=center, inner sep=3pt, minimum height=7mm, text=engTinta, sinpartir},
  nuevo/.style={bloque, cN}, pre/.style={bloque, cP}, estado/.style={bloque, cE}, algo/.style={bloque, cG},
  lineal/.style={draw=engTinta, rectangle, align=center, inner sep=2.5pt, minimum height=5.2mm, minimum width=11mm, font=\footnotesize, text=engTinta},
  cuello/.style={draw=engTinta, trapezium, trapezium left angle=68, trapezium right angle=68, align=center, inner ysep=2.5pt, inner xsep=0.5pt, minimum height=5.6mm, font=\footnotesize, text=engTinta},
  cuelloh/.style={cuello, inner xsep=3.5pt, inner ysep=4pt, font=\scriptsize},
  norma/.style={draw=engTinta, double, double distance=0.9pt, rectangle, inner sep=1.5pt, minimum height=3.8mm, minimum width=15mm, font=\scriptsize, text=engTinta},
  activ/.style={draw=engTinta, rounded rectangle, fill=white, inner ysep=2pt, inner xsep=4pt, minimum height=4.6mm, font=\footnotesize, text=engTinta},
  opc/.style={draw=engTinta, circle, fill=white, inner sep=0pt, minimum size=4.4mm, font=\small\boldmath, text=engTinta},
  tensor/.style={draw=engTinta, rectangle, rounded corners=1pt, cE, inner sep=2.5pt, minimum height=5.2mm, font=\footnotesize, text=engTinta, align=center},
  almacen/.style={draw=engTinta, cylinder, shape border rotate=90, aspect=0.18, cE, align=center, inner sep=3pt, text=engTinta, sinpartir},
  pila/.style={double copy shadow={shadow xshift=0.8mm, shadow yshift=0.8mm}},
  cont/.style={draw=engTinta!60, rounded corners=3pt, inner sep=0pt},
  contN/.style={cont, fill=engNuevo!7}, contP/.style={cont, fill=engPre!8},
  contG/.style={cont, fill=black!4}, contB/.style={cont, fill=white},
  conttit/.style={font=\scriptsize\bfseries, text=engTinta, inner sep=2pt, align=left},
  perdida/.style={bloque, fill=white, line width=0.9pt},
  dato/.style={align=center, inner sep=1.5pt, font=\scriptsize, text=engTinta},
  titulo/.style={align=center, inner sep=1pt, font=\small\itshape, text=engTinta},
  marco/.style={draw=engTinta!55, dashed, rounded corners=3pt, inner sep=5pt},
  singrad/.style={dashed},
}

\newcommand{\modelo}{\textsc{vmfstream}}

\newcommand{\R}{\mathbb{R}}
\DeclareMathOperator{\softmax}{softmax}

\usepackage{hyperref}
\hypersetup{colorlinks=true,linkcolor=engNuevo,citecolor=engNuevo,urlcolor=engNuevo}

\newif\ifanonymous
\anonymousfalse
\ifanonymous\newcommand{\theauthors}{the authors}\else\newcommand{\theauthors}{the author}\fi

\makeatletter
\def\@IEEEsectpunct{\ \ }  %
\renewcommand\paragraph{\@startsection{paragraph}{4}{\z@}{1.2ex plus 0.4ex minus 0.2ex}{-0.6em}{\normalfont\normalsize\bfseries}}
\makeatother

\newcommand{\swatch}[3]{\raisebox{0pt}[0.9\height][0.1\depth]{\fcolorbox{white}[HTML]{#1}{\makebox[0.7em]{\textcolor{#2}{\bfseries #3}}}}}

\newcommand{\vz}{\bm{z}}
\newcommand{\vmu}{\bm{\mu}}
\newcommand{\vS}{\bm{S}}
\DeclareMathOperator*{\argmax}{arg\,max}

\usepackage{pdfpages}
\begin{document}

\title{\modelo: An Online Memory for Story Discovery That Adapts to the News Stream at Two Time Scales}

\ifanonymous
\author{Anonymous Authors}
\else
\author{Manuel~Couto~Pintos%
\IEEEcompsocitemizethanks{\IEEEcompsocthanksitem M. Couto Pintos is with CiTIUS (Centro Singular de Investigaci\'on en Tecnolox\'ias Intelixentes), Universidade de Santiago de Compostela, Spain.}}
\fi

\IEEEtitleabstractindextext{\begin{abstract}
Online story discovery groups news articles into stories as they arrive. We present \modelo{}, an online memory operating at two time scales: a one-time offline adaptation of its sentence encoder on the events of a disjoint year, and gradient-free updates of von Mises--Fisher nodes that accumulate and forget sufficient statistics with every incoming article. With one configuration chosen on a development stream and one run per test set, it reaches B-cubed F1 0.899, 0.861 and 0.877 on News14, WCEP18 and WCEP19, above SCStory and HRSTORY on every metric and test set, though with event labels SCStory does not use. It trains nothing on the stream: on one CPU thread it runs three times faster than SCStory on a GPU, with 1.3 MB of state against 260 to 480 MB. To remove the need for labelled development data, it can instead choose its granularity daily from the silhouette of its clusters, reaching the same level at over a hundred times the cost. With nothing trained, it beats every training-free baseline. LLM-generated node narrations let an LLM reader assign held-out articles at least as well as the human summary, though not significantly better than keywords, and 92\% of their claims are entailed by the cited exemplars.
\end{abstract}
}

\maketitle
\IEEEdisplaynontitleabstractindextext
\IEEEpeerreviewmaketitle

\section{Introduction}
\label{sec:intro}

Every day, news outlets publish articles about events that are still unfolding. Some articles report new developments in ongoing stories; others describe events that have not been reported before. Some stories grow, while others gradually disappear from the news. Following this stream requires a system to decide, article by article, which story each article belongs to, whether it starts a new one, and how stories evolve over time. This is the task of \emph{online story discovery} \citep{allan2002tdt,miranda2018multilingual,yoon2023scstory}. Such a system must make every decision using only the articles seen so far, keep its computational cost independent of the length of the stream, and maintain a representation that people can inspect.

The reference approach relies on repeated training to keep up with the stream. SCStory \citep{yoon2023scstory}, whose released test sets form the standard benchmark, fine-tunes a story-indicative encoder every day using a sliding window of recent articles. This requires carrying the encoder, its optimiser and a week of sentence embeddings from one day to the next. It also relies on a fixed similarity threshold and a minimum story size set for each dataset. This raises a basic question: \emph{must a system relearn its weights every day to keep track of the news?}

We argue that it does not. A news stream changes at different speeds, and these changes need not be handled in the same way. Individual stories appear and fade over days. By contrast, the ability to recognise that two articles describe the same   depends on a more general representation, which can be learned once and transferred across years. Treating both changes as a single learning problem makes adaptation unnecessarily costly and difficult to inspect. We propose instead to match each time scale with a different mechanism: statistics that are added and forgotten as articles arrive, and gradient-based learning only for representations transferred across streams. How finely articles should be grouped into stories varies across collections; it can be fixed on a development stream, or chosen without labels as the stream unfolds.

We introduce \modelo{} (Section~\ref{sec:method}), an online memory built around this principle. Rather than updating model weights as the news unfolds, it maintains a small set of inspectable nodes that evolve with the stream, adapting at two time scales:

\begin{itemize}
\item \emph{Article by article}, without gradients. Each story is a node: a von Mises--Fisher distribution on the sphere \citep{banerjee2005vmf}, summarised by a few statistics. When an article arrives, the memory scores it against every node and against a slot for a new story, and turns the scores into probabilities. The score of a node combines how close the article is to its centre, sharpened by the concentration of the node, with the amount of recent mass the node has, through a Chinese-restaurant prior \citep{aldous1985exchangeability}; the new-story slot scores with a uniform density. The article is added to the statistics of the most probable node (or spread over the nodes by their probabilities), and opens a new node when the new-story slot wins. All statistics fade over time, so the cost of a step grows with the number of nodes, not with the length of the stream, and every quantity in the memory (a node's centre, mass, concentration, and age) can be read directly.
\item \emph{Across streams}, with gradients, once. The sentence encoder is adapted with low-rank adapters \citep{hu2022lora} and a contrastive loss between articles of the same event, from a year disjoint from every evaluation stream, and then frozen.
\end{itemize}
As an alternative to fixing its configuration on development, the memory can also choose its granularity \emph{day by day}, without labels: several configurations read the stream side by side, and at the end of each day the memory publishes the assignments of the one whose clusters have the highest silhouette over the windows already closed, without looking at the future or at any label.

We evaluate \modelo{} on SCStory's three test sets (Section~\ref{sec:setup}) under a strict protocol: every hyperparameter is chosen on a development stream from another year, each variant runs once, unchanged, on each test set, and every comparison has a threshold fixed in advance; negatives are reported as negatives. With the adapted encoder and a single configuration chosen on development, \modelo{} is above SCStory in B$^3$ F1, AMI and ARI on all three test sets, by 0.024 to 0.034, and above the more recent HRSTORY \citep{zhou2025hrstory} on all nine scores, by 0.002 to 0.014. It trains nothing on the test streams: on one CPU thread it reads a day of stream 2.7 to 3.4 times faster than SCStory on a GPU, and carries 1.3~MB from one day to the next against SCStory's 260 to 480~MB. The comparison has one asymmetry: the encoder adaptation uses event labels from a disjoint year, which SCStory does not use. Choosing the granularity online instead, without labels, reaches the same level (0.900, 0.860 and 0.873) at over a hundred times the cost of one memory. Without the encoder adaptation, with nothing trained, the memory with its online granularity is above SCStory on one of the three test sets and above every training-free method on all three.

The negative results sharpen the answer. Every attempt to move gradient learning to the faster time scale failed its threshold. Training the projection makes stories more separable but shifts the absolute similarity scale on which the memory decides, and the memory fuses stories; a learned prior never beats the analytic one. Adapting the encoder from the stream, with the memory's own nodes as positives, fuses stories unless the projection is recentred after each update, and even then helps only on the streams with the most articles per day; learning the pooling of sentences in the same way splits them. What changes within a stream is better tracked by statistics; gradients pay off for representations that transfer across streams.

\paragraph{Contributions.}
\begin{enumerate}
\item An online memory for story discovery built from vMF components with additive, forgotten statistics, a forgotten Chinese-restaurant prior and a uniform new-story slot, whose read is a cross-attention with posterior assignments as weights (Section~\ref{sec:method}). With nothing trained, it is above every training-free method run under the same protocol, and above USTORY \citep{yoon2023ustory} in B$^3$ F1, on all three test sets (Section~\ref{sec:results}).
\item A label-free, online choice of granularity (Section~\ref{sec:granularity}). The memory's own likelihood prefers nodes finer than stories, so the grain of a story is a convention of the labels; the silhouette of the memory's clusters, computed day by day on closed windows, recovers it: online, it reaches the level of the configuration chosen with development labels, and loses 0.001 to 0.011 in B$^3$ F1 against the same choice made with the whole stream in view.
\item A map of where gradient learning helps such a memory (Section~\ref{sec:learning}). An encoder adapted on the events of a disjoint year transfers and puts a single memory above SCStory and HRSTORY on every metric of every test set; six ways of learning at the faster scale fail their thresholds.
\item A measurement of cost against SCStory's released code, in time per day and in state carried between days, which neither SCStory nor USTORY report (Section~\ref{sec:results}), and an analysis of the memory's errors and noise floor (Section~\ref{sec:analysis}).
\item A narrator that explains each node with a short paragraph citing the node's own exemplars, evaluated by \emph{sufficiency}, whether a reader can assign held-out articles to their story from the narration alone, and by \emph{fidelity}, whether the cited exemplars entail each claim, with a control of deliberately mixed nodes (Sections~\ref{sec:narrator} and \ref{sec:narration-results}).
\end{enumerate}

\section{Related work}
\label{sec:related}

\paragraph{Story discovery from news streams.}
Topic detection and tracking first formalised the detection of new events and the tracking of ongoing ones in news streams \citep{allan2002tdt}. Later systems assign each article, on arrival, to an existing cluster or start a new one. \citet{miranda2018multilingual} use learned similarities for this decision and introduce the Newsfeed corpus, which we use for development. More recent systems address online story discovery on a common benchmark of three news streams \citep{yoon2023scstory}. USTORY \citep{yoon2023ustory} provides a training-free approach, SCStory \citep{yoon2023scstory} learns article representations through continual, label-free contrastive training on a sliding window, and HRSTORY \citep{zhou2025hrstory} reports higher scores than SCStory on all three streams. PromptStream \citep{hatefi2024promptstream}, also trained on the stream, reports higher scores with 3-day windows instead of the benchmark's 7; Section~S6 of the supplementary material compares them. SCStory represents each article through attention over its sentences and assigns it to an active story by thresholded similarity, which requires daily gradient updates, a fixed threshold and a minimum story size chosen for each dataset. Our approach differs in how it maintains and updates stories: rather than continually adapting an encoder, \modelo{} updates an explicit probabilistic memory through additive and forgotten statistics.

\paragraph{Fast and slow adaptation.}
Separating fast storage of new information from slow learning of general patterns has a long history: in complementary learning systems \citep{mcclelland1995cls}, a fast system stores individual experiences and a slower one gradually learns their shared structure, so that new information does not overwrite what is known. We apply a related principle at two time scales: the memory updates its statistics with each article, and its encoder is adapted once, across streams.

\paragraph{Online nonparametric clustering on the sphere.}
An online clustering method must decide when an observation should open a new cluster. DP-means and its dynamic variants open one when an observation is far from all centres \citep{kulis2012dpmeans,campbell2013dynamicmeans}. Bayesian approaches use a prior over assignments instead: dependent Dirichlet process mixtures of von Mises--Fisher components \citep{straub2015ddpvmf} and Dirichlet--Hawkes processes for document streams \citep{du2015dhp}. Others maintain cluster approximations as data arrive, through streaming inference for nonstationary mixtures \citep{schaeffer2022streaming,dinari2022scstream}. \citet{banerjee2007topic} cluster text streams online with von Mises--Fisher components and forgotten counts, but a fixed number of clusters. \modelo{} uses a streaming mixture of von Mises--Fisher components \citep{banerjee2005vmf,gopal2014vmf} with a Chinese-restaurant prior \citep{aldous1985exchangeability}. It favours a simple update over general inference: one pass, one decision per article, and additive statistics with exponential forgetting. A uniform-density component stands for a new node, as in the online prototype memory of \citet{ren2021online}, so opening one is a likelihood comparison rather than a distance threshold.

\paragraph{Choosing the granularity without labels.}
Most online clustering methods require their granularity to be specified in advance, through a concentration parameter or a distance threshold. Story-discovery systems face a similar issue: SCStory, for instance, fixes its similarity threshold and sets a minimum story size for each dataset. Yet the right granularity is not intrinsic to the data alone: in news, it also depends on how annotators group events into stories. Internal indices score a partition without labels; the silhouette \citep{rousseeuw1987silhouettes} measures how well each observation fits its own cluster relative to the nearest alternative. We use it to choose the memory's granularity online, on windows already closed. Unlike the memory's own likelihood, which favours nodes finer than the annotated stories, it recovers the annotations' granularity without labels (Section~\ref{sec:granularity}).

\paragraph{Memory as attention over slots.}
Slot attention \citep{locatello2020slot}, modern Hopfield networks \citep{ramsauer2021hopfield} and memory-augmented networks \citep{graves2016dnc,henaff2017entnet} read a memory by attending over a set of slots, and \citet{krimmel2024attention} relate slot attention to the E-step of a von Mises--Fisher mixture. \modelo{} reads its memory the same way, but its attention parameters are not learned: the keys, temperatures and biases are derived from the nodes' sufficient statistics and the prior over their masses. The attention weights are therefore posterior responsibilities, and the memory's state can be inspected directly.

\paragraph{Describing clusters with language models.}
Topic models are often summarised by their top words and assessed with human intrusion tests \citep{chang2009tealeaves}. Large language models can instead generate and refine natural-language descriptions of topics \citep{pham2024topicgpt,mu2024llmtopic}. However, a fluent description is not necessarily a faithful one. Generation with citations aims to make generated statements traceable to their supporting sources \citep{gao2023alce}, while entailment-based evaluation checks whether generated claims are supported by the evidence provided \citep{laban2022summac}. We combine these ideas in a narrator that describes each memory node using its own exemplars and cites the articles supporting its claims. We evaluate a description by its \emph{sufficiency}, whether a reader can assign held-out articles to their stories from it alone, and its \emph{fidelity}, whether the cited exemplars support its claims.

\begin{figure*}[t]
\input{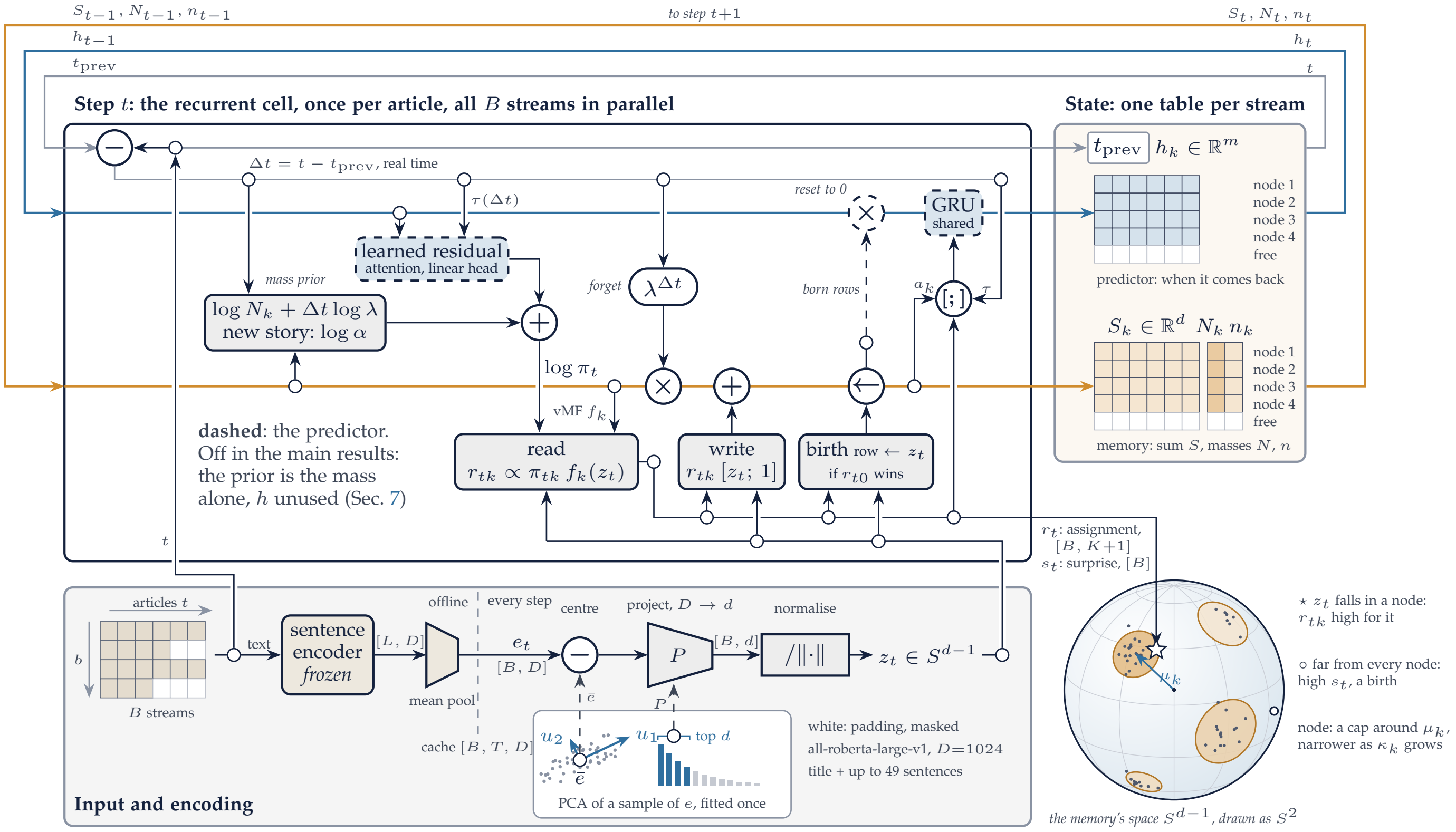}
\caption{One step of \modelo: a recurrent cell whose state is a table with one row per node.}
\label{fig:arq}
\end{figure*}

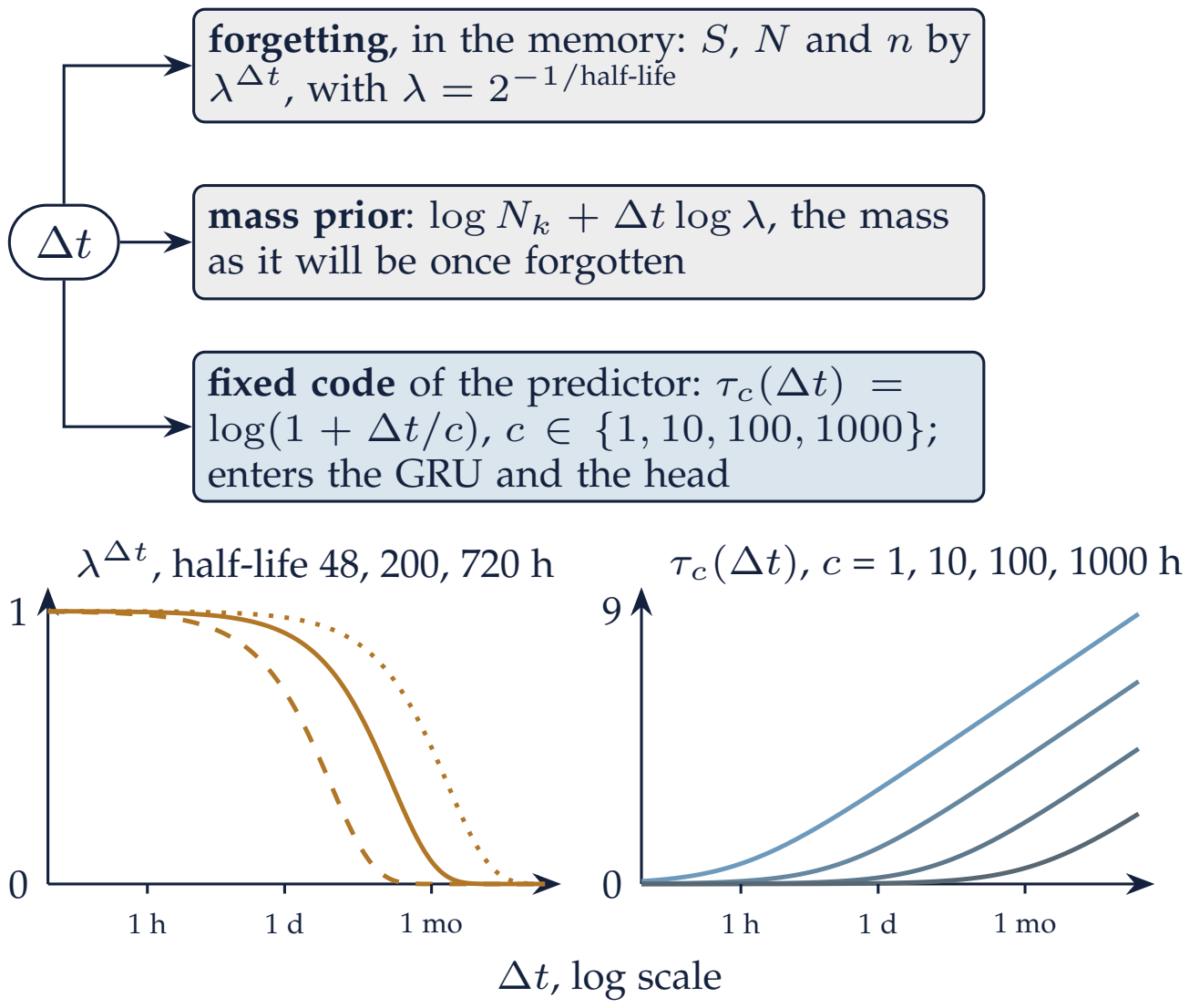
\begin{figure}[t]
\centering
\sbox0{\centering
\begin{tikzpicture}[eng, font=\scriptsize,
  usa/.style={draw=engTinta, rounded corners=2pt, align=left, inner sep=2.5pt, font=\scriptsize, text width=4.75cm}]
\node[activ] (dt) at (0.45,4.55) {$\Delta t$};
\node[usa, cG, anchor=west] (a) at (1.25,5.65) {\textbf{forgetting}, in the memory: $S$, $N$ and $n$ by $\lambda^{\Delta t}$, with $\lambda = 2^{-1/\text{half-life}}$};
\node[usa, cG, anchor=west] (b) at (1.25,4.55) {\textbf{mass prior}: $\log N_k + \Delta t\log\lambda$, the mass as it will be once forgotten};
\node[usa, cN, anchor=west] (c) at (1.25,3.4) {\textbf{fixed code} of the predictor: $\tau_c(\Delta t) = \log(1 + \Delta t/c)$, $c \in \{1, 10, 100, 1000\}$; enters the GRU and the head};
\draw[->] (dt.north) |- (a.west); \draw[->] (dt) -- (b.west); \draw[->] (dt.south) |- (c.west);
\def\sx{0.62} \def\sy{1.7}
\begin{scope}[shift={(0.35,0.55)}]
  \draw[->] (0,0) -- (5*\sx+0.1,0); \draw[->] (0,0) -- (0,\sy+0.15);
  \foreach \h/\e in {48/dashed, 200/solid, 720/dotted} {
    \draw[\e, engEstado!85!black, line width=0.8pt] plot[domain=-1:4, samples=90, smooth] ({(\x+1)*\sx}, {\sy*exp(-0.693147*pow(10,\x)/\h)});
  }
  \node[anchor=south west, align=left] at (0.05,\sy+0.05) {$\lambda^{\Delta t}$, half-life 48, 200, 720 h};
  \node[anchor=east] at (0,\sy) {1}; \node[anchor=east] at (0,0) {0};
\end{scope}
\begin{scope}[shift={(4.05,0.55)}]
  \draw[->] (0,0) -- (5*\sx+0.1,0); \draw[->] (0,0) -- (0,\sy+0.15);
  \foreach \c/\o in {1/100, 10/75, 100/55, 1000/35} {
    \draw[engNuevo!\o!black!70, line width=0.8pt] plot[domain=-1:4, samples=90, smooth] ({(\x+1)*\sx}, {\sy*ln(1+pow(10,\x)/\c)/9.3});
  }
  \node[anchor=south west] at (0.05,\sy+0.05) {$\tau_c(\Delta t)$, $c$ = 1, 10, 100, 1000 h};
  \node[anchor=east] at (0,\sy) {9}; \node[anchor=east] at (0,0) {0};
\end{scope}
\foreach \ox in {0.35, 4.05} {
  \foreach \v/\l in {0/1 h, 1.380/1 d, 2.857/1 mo} {
    \draw (\ox+\v*0.62+0.62,0.55) -- ++(0,-0.06) node[below, font=\tiny] {\l};
  }
}
\node at (3.85,-0.05) {$\Delta t$, log scale};
\end{tikzpicture}}\resizebox{\columnwidth}{!}{\usebox0}
\caption{Time: where $\Delta t$ enters, and how forgetting and the code $\tau$ respond.}
\label{fig:tiempo-uso}
\end{figure}

\section{The memory}
\label{sec:method}

\modelo{} reads a stream of articles $x_1, x_2, \dots$ with arrival times $t_1 \le t_2 \le \dots$ and assigns each article, on arrival, to a node of a working memory. A node stands for a story. Nothing in the memory is trained: its state is a set of additive statistics, and every operation on it is a closed-form function of that state. Figure~\ref{fig:arq} shows one step as a recurrent cell whose state is a table with one row per node. The cell also has a predictor, a learned residual on the prior carried by one recurrent state per node. It is off in every result of Section~\ref{sec:results}, where the prior is the mass alone; it is one of the learning variants of Section~\ref{sec:learning}.

\subsection{From an article to a point on the sphere}
\label{sec:projection}
An article is embedded by a frozen sentence encoder as $\bm{e}_t \in \R^D$ (Section~\ref{sec:setup}) and projected to the unit sphere $\mathbb{S}^{d-1}$,
\begin{equation}
\vz_t = \frac{P(\bm{e}_t - \bar{\bm{e}})}{\lVert P(\bm{e}_t - \bar{\bm{e}}) \rVert},
\label{eq:projection}
\end{equation}
where the rows of $P \in \R^{d \times D}$ are the $d$ leading principal directions of the development stream and $\bar{\bm{e}}$ is its mean. Removing the mean matters: sentence embeddings share a large common component that would otherwise place every article on the same side of the sphere. The projection is fitted once, on development data, and never sees a test stream.

\subsection{State}
The memory holds at most $K$ nodes. Node $k$ keeps three statistics:
\begin{itemize}
\item $\vS_k \in \R^d$, the forgotten sum of the points written to it;
\item $N_k \ge 0$, its forgotten mass;
\item $n_k \ge 0$, a forgotten pseudo-mass without direction, set to $n_0$ when the node is born.
\end{itemize}
All three decay in real time with a single half-life $h$ (Figure~\ref{fig:tiempo-uso}): between two articles separated by $\Delta t$, each is multiplied by $\lambda^{\Delta t}$ with $\lambda = 2^{-1/h}$. Because the statistics are sums, two nodes can be merged by adding them and a node's history can be recomputed exactly from the log of what was written to it.

\subsection{Density of a node}
Each node defines a von Mises--Fisher density $f_k(\vz) = C_d(\kappa_k) \exp(\kappa_k \vmu_k^\top \vz)$, with centre and concentration derived from its statistics:
\begin{gather}
\vmu_k = \frac{\vS_k}{\lVert \vS_k \rVert}, \qquad
\bar R_k = \frac{\lVert \vS_k \rVert}{N_k + n_k}, \nonumber\\
\kappa_k = \min\!\left(\frac{\bar R_k (d - \bar R_k^2)}{1 - \bar R_k^2},\; \kappa_{\max}\right).
\label{eq:density}
\end{gather}
The concentration is the approximation of \citet{banerjee2005vmf}. Without the pseudo-mass, a node holding a single article would have $\bar R_k = 1$ and infinite concentration; the pseudo-mass shrinks the mean resultant length of young nodes and is forgotten at the same rate as the mass, so forgetting a node does not change its concentration. The cap $\kappa_{\max}$ bounds how narrow a node can become (Section~\ref{sec:analysis}). The log normaliser $\log C_d(\kappa)$ is computed with the uniform asymptotic expansion of the modified Bessel function, which stays finite at $\kappa = 0$.

\subsection{Read}
\label{sec:read}
An article arriving $\Delta t$ after the previous one is read against the memory before anything is written. Slot~0 stands for a story not yet in memory, with the uniform density on the sphere, $f_0 = \Gamma(d/2) / (2\pi^{d/2})$; slots $1..K$ are the active nodes. The prior is a Chinese restaurant process over the masses as they will be at arrival, already forgotten:
\begin{equation}
\pi_0 \propto \alpha, \qquad \pi_k \propto \lambda^{\Delta t} N_k .
\label{eq:prior}
\end{equation}
The read is the posterior over slots,
\begin{equation}
r_{t,k} = \softmax_k \big( \log \pi_k + \log f_k(\vz_t) \big), \qquad k = 0, \dots, K,
\label{eq:read}
\end{equation}
and the surprise of the article is $s_t = -\log \sum_k \pi_k f_k(\vz_t)$. For the active nodes, $\log f_k(\vz_t) = \kappa_k \vmu_k^\top \vz_t + \log C_d(\kappa_k)$: the read is a cross-attention of the article (query) over the node centres (keys), where each key has its own temperature $\kappa_k$ and its own bias $\log C_d(\kappa_k) + \log \pi_k$. It returns the attention weights, not a mixture of values. A long gap makes the new-story slot more likely, because the masses have been forgotten and $\alpha$ has not.

\subsection{Write and birth}
\label{sec:write}
After the read, every statistic is forgotten by $\lambda^{\Delta t}$ and the article is added to the nodes with its read weights:
\begin{gather}
\vS_k \leftarrow \lambda^{\Delta t} \vS_k + r_{t,k} \vz_t, \nonumber\\
N_k \leftarrow \lambda^{\Delta t} N_k + r_{t,k}, \qquad n_k \leftarrow \lambda^{\Delta t} n_k .
\label{eq:write}
\end{gather}
If the new-story slot gets the largest weight, $r_{t,0} > \max_{k \ge 1} r_{t,k}$, a node is born in the first free row with $\vS = r_{t,0} \vz_t$, $N = r_{t,0}$ and $n = n_0$. If the memory is full, the new node takes the row of the node with least mass, which is lost. The article is assigned to the node born for it, or otherwise to $\argmax_{k \ge 1} r_{t,k}$; this assignment, made on arrival, is what is evaluated.

\subsection{Variants}
\label{sec:variants}
Three options change the memory and are off by default; with all of them off the memory is exactly the one above. They are evaluated as ablations (Section~\ref{sec:analysis}).
\begin{itemize}
\item \textbf{Hard write}: the whole article is written to the winning slot instead of being spread by the read weights.
\item \textbf{Expiry} $\varepsilon$: a node whose forgotten mass at arrival is below $\varepsilon$ leaves the memory before the read. Without it, a dormant node with negligible mass can still capture an article: in high dimension a sharp density outweighs a small prior.
\item \textbf{Shared concentration}: every node reads with the same $\kappa$, so the read is a cosine at a fixed temperature.
\end{itemize}

\subsection{Cost and inspection}
A step costs $O(Kd)$ time and the memory holds $O(Kd)$ numbers, whatever the length of the stream; with $K = 256$ and $d = 256$ that is about 66,000 numbers per node table. The memory has no weights: $P$ and $\bar{\bm{e}}$ are fitted once by principal components, and the hyperparameters are $\alpha$, $n_0$, $h$, $d$, $K$ and $\kappa_{\max}$. Every quantity that drives a decision is a named statistic of a node, so each assignment can be explained by the terms of Eq.~(\ref{eq:read}): how close the article is to each centre, how concentrated and how massive each node is, and how much the gap since the last article has forgotten.

\section{Narrating a node}
\label{sec:narrator}

The third goal of this work is to let a reader understand what each story is about. A cluster of articles does not describe its own content. The usual description, a list of its most representative words, is useful but terse: it points to a topic without saying what happened, who was involved or how the story developed. A short text can say all of that. Because each node of the memory keeps its own articles, and a centre that follows the story as it unfolds, it can be described in a few sentences written from those articles, and each sentence can be checked against the articles it cites.

\paragraph{Exemplars.} For a node, take its articles in order of arrival. The first 60\% form the \emph{pool} from which exemplars are drawn; the rest are kept away from the narrator and used for evaluation (Section~\ref{sec:narration-protocol}). The exemplars are the five pool articles closest to the node's centre, then three more chosen by maximal marginal relevance for diversity; an article with cosine at least 0.95 to one already chosen is skipped as a duplicate, since agencies' wire copy is run by many outlets. The centre weighs the pool as the memory does, $\lambda^{\,t_{\text{end}} - t_i}$ at the end of the pool, so that the central exemplars are those of the node's present and not of its beginning. Each exemplar is shown as its title and opening, cut at the last sentence end within about 800 characters.

\paragraph{Narration.} A local instruction-tuned language model \citep{yang2025qwen3} receives the numbered exemplars and, as contrast, the most central title of each of the three nodes closest to this one. It writes one paragraph of two to four sentences: the event, who is involved, where and when, and how it develops, saying what sets the story apart from the related ones. It may use only facts that the exemplars state, and it ends every sentence with the numbers of the exemplars that support it. A second pass of the same model then removes from the paragraph what the cited exemplars do not state.

\paragraph{Claims.} A claim is the text up to a citation; text after the last citation is one uncited claim. A narration is thus a list of claims, each with the exemplars it cites, and fidelity is measured claim by claim (Section~\ref{sec:narration-protocol}).

The instructions, the exemplar length and the second pass were set on WCEP18; WCEP19 is the test stream, read once with everything frozen (Section~\ref{sec:narration-results}).

\section{Experimental setup}
\label{sec:setup}

\subsection{Data}
\label{sec:data}

\begin{table}[t]
\centering
\caption{Streams.}
\label{tab:data}\footnotesize\setlength{\tabcolsep}{4pt}
\begin{tabular}{@{}llrrl@{}}
\toprule
Role & Stream & Articles & Stories & Period \\
\midrule
Development & Newsfeed (en) \citep{miranda2018multilingual} & 4,519 & 76 & 2015 \\
Test & News14 \citep{yoon2023scstory} & 16,136 & 788 & 2014 \\
Test & WCEP18 \citep{yoon2023scstory} & 47,038 & 828 & 2018 \\
Test & WCEP19 \citep{yoon2023scstory} & 29,931 & 519 & 2019 \\
\bottomrule
\end{tabular}
\end{table}

Table~\ref{tab:data} lists the streams. The three test sets are the files released with SCStory; WCEP18 and WCEP19 take their stories from the Wikipedia Current Events Portal through WCEP-MDS \citep{gholipourghalandari2020wcep}, whose event identifiers they keep, so each test story has a human-written summary. For development we use the English part of the Newsfeed corpus of \citet{miranda2018multilingual}, restricted to 2015. News14 comes from the same corpus, but from 2014, and no article of the development stream appears in any test set.

WCEP-MDS events from 2016 are reserved for training the encoder in Section~\ref{sec:encoder} and overlap no evaluation stream; a fourth test stream built from its 2017 events, on which nothing was chosen, is reported in Section~S5 of the supplementary material.

\subsection{Representation}
Except for the adapted encoder E2 (Section~\ref{sec:encoder}), all methods read the same frozen representation, SCStory's SBERT baseline: an article is the mean of the unit sentence embeddings of its title and up to 49 sentences, with \texttt{all-roberta-large-v1} \citep{reimers-gurevych-2019-sentence} and spaCy sentence boundaries. The projection of \modelo{} is fitted on the development stream.

\subsection{Protocol and metrics}
We reproduce SCStory's evaluation from its code. The stream is cut into 7-day windows that slide by one day, and in each window the assignments the articles received \emph{on arrival} are compared with the stories by B$^3$ precision, recall and F1 \citep{bagga1998bcubed,amigo2009bcubed}, adjusted mutual information \citep{vinh2010ami} and the adjusted Rand index \citep{hubert1985ari}; scores are averaged over windows. As in SCStory's code, a window whose last day has no articles is skipped, which leaves 328, 360 and 234 windows on News14, WCEP18 and WCEP19. Our numbers for the published methods are taken from the papers that report them: SCStory's Table~1, USTORY's Table~2 and HRSTORY's Table~2.

\subsection{Selection}
Every method chooses its hyperparameters by mean B$^3$ F1 on the development stream, within a fixed grid; the chosen configuration is then run once, unchanged, on each test set. For \modelo{} the grid covers $\alpha$, $n_0$, $h$ and $d$ (with $K = 256$ and $\kappa_{\max} = 500$), searched in two rounds: the second widened every axis on which the first had chosen an edge value. The chosen configuration is $\alpha = 0.01$, $n_0 = 1$, $h = 48$\,h and $d = 256$, interior to the joint grid, with development F1 0.8645. With E2, the same procedure on the re-encoded development stream adds expiry ($\varepsilon = 0.1$), hard write and $\kappa_{\max} = 350$ (Section~\ref{sec:variants}); this single configuration gives our main result.

\paragraph{Baselines.} We compare with three training-free baselines run under the same protocol. \emph{Online spherical $k$-means} receives as many clusters as \modelo{} opens on each stream (547, 617, 379). \emph{Online BERTopic} \citep{grootendorst2022bertopic} follows its documented online recipe (incremental PCA, mini-batch $k$-means, online vectoriser), one day per batch, mean of five seeds. A \emph{windowed threshold} applies SCStory's assignment rule to the frozen encoder (threshold 0.60, chosen on development). We also report the published SCStory, USTORY \citep{yoon2023ustory} and HRSTORY \citep{zhou2025hrstory} with the same SBERT input (USTORY from its own paper: the USTORY row of HRSTORY's table repeats SCStory's numbers on WCEP), and, from SCStory's table, the other baseline with the highest B$^3$ F1 with SBERT, with all its scores. The published baselines chose their thresholds on the test data, and USTORY tuned its hyperparameters ``to get the best results'' and set its minimum story size to the average number of articles of a story per day in each dataset.

\paragraph{Gates.} Every comparison in Sections~\ref{sec:results}, \ref{sec:learning} and \ref{sec:analysis} was given in advance a threshold the result had to clear; we call it a gate, and a gate that is not cleared is reported as a negative result. The main one, \textbf{HB}, asked \modelo{} to reach at least the B$^3$ F1 of online BERTopic and of online $k$-means on each of the three test sets.

\paragraph{Noise floor.} Small perturbations can change the memory's course: when the decision to open a node is nearly tied, a tiny change tips it, and every later decision follows from it. Perturbing the embeddings by $10^{-6}$ five times gives standard deviations of B$^3$ F1 of 0.0000 on development, 0.0011 on News14, 0.0020 on WCEP18 and 0.0014 on WCEP19. We therefore read differences below $\pm 0.003$ on test as noise, and every gate on an improvement asks for at least $+0.005$. The number of CPU threads is another such perturbation: a run is deterministic for a given number of threads, but the order of floating-point sums changes with it, and E2 on News14 gives 0.8735, 0.877 and 0.880 with three thread counts. Rerunning every \modelo{} row of Table~\ref{tab:main} but the two online-silhouette rows with eight thread counts from 1 to 16 gives standard deviations of B$^3$ F1 of 0.0006--0.0017 without expiry and exactly zero with it: every configuration that expires dormant nodes gives the same result whatever the thread count. We think, without having tested it, that the near ties broken by rounding are captures by nodes of negligible mass, which expiry removes before the read. Every gate of those rows reads the same on the mean of the eight runs as on a single run; the online-silhouette rows ran once, with four threads.

\subsection{Narration protocol}
\label{sec:narration-protocol}
The narrator is developed on WCEP18 and tested on WCEP19 (Section~\ref{sec:narrator}); the memory is the analytic configuration above, untouched. Nodes with at least ten articles are narrated. For each node, up to five articles from the part kept away from the narrator that belong to the node's majority story are held out.

\paragraph{Sufficiency.} A reader (the same language model, with a separate instruction) sees a held-out article and five descriptions, of its node and of the four nodes closest to it among those active in the week before the article, in a seeded order, and picks one. Four conditions use the same items and candidates: the narration; the node's top ten words by class-based TF--IDF over its pool \citep{grootendorst2022bertopic}, the usual description of a topic and our floor; the human WCEP summary of the node's majority story, the ceiling; and the exemplar titles, cut to the length of the narration. A second reader without a language model picks the description with the highest cosine to the article.

\paragraph{Fidelity.} A claim is supported if a premise drawn from the exemplars it cites (their concatenation, each exemplar, or each of their sentences, the sentence-level maximum of \citet{laban2022summac}) entails it with probability at least 0.5 under a zero-shot NLI model \citep{laurer2023universal}; an uncited claim is unsupported.

\paragraph{Mixed control.} For 50 random pairs of nodes, the narrator receives the four central exemplars of each, interleaved. The held-out articles of each node are read against the mixed narration in place of the pure one. A narration that tracks its node should lose sufficiency when its node is not one story.

\paragraph{Gates.} The narrator has four: (1) narrations beat top words, by a one-sided paired Wilcoxon test over nodes \citep{wilcoxon1945ranking}, $p < 0.05$; (2) they reach at least the reference minus 0.05; (3) fidelity is at least 0.95; (4) pure narrations beat mixed ones, $p < 0.05$.

\begin{figure*}[t]
\centering
\includegraphics[width=\textwidth]{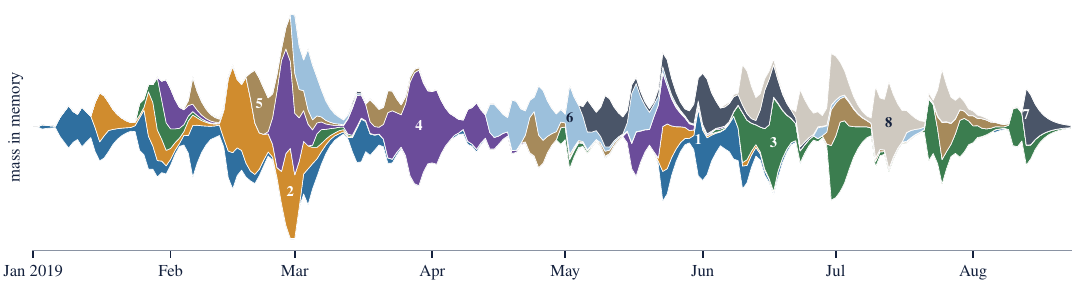}\\[3pt]
{\footnotesize\setlength{\tabcolsep}{3pt}\renewcommand{\arraystretch}{1.1}
\begin{tabularx}{\textwidth}{@{}c l X@{}}
\toprule
& node words (articles) & two most central titles \\
\midrule
\swatch{2F6F9F}{white}{1} & \textbf{border, mexico, shutdown} (500) & \emph{GOP senators appear ready to block Trump border declaration}; \emph{Republicans try to limit defections, criticism of Trump emergency declaration} \\
\swatch{D08C2E}{white}{2} & \textbf{pakistan, indian, attack} (463) & \emph{India warns of ‘crushing response’ to Kashmir suicide attack}; \emph{Kashmir car bomb kills 44; India demands Pakistan act against...} \\
\swatch{3B7D4F}{white}{3} & \textbf{hong, kong, extradition} (512) & \emph{Hong Kong braces for more protests on handover anniversary}; \emph{Hong Kong prepares for pro-democracy march amid extradition bill anger} \\
\swatch{6B4C9A}{white}{4} & \textbf{brexit, theresa, deal} (710) & \emph{British MPs to vote on Brexit options}; \emph{Prime Minister May says she'll step down if Brexit deal OK'd} \\
\swatch{A68A5B}{white}{5} & \textbf{korea, kim, north} (367) & \emph{North Korea's Kim to meet Putin at crucial diplomatic moment}; \emph{N. Korea confirms Kim 'soon' to visit Russia: KCNA} \\
\swatch{9CC0DC}{engTinta}{6} & \textbf{biden, presidential, blasio} (386) & \emph{Ex-Vice President Biden launches 2020 presidential campaign}; \emph{Ex-Vice-President Joe Biden launches 2020 White House bid} \\
\swatch{4A5568}{white}{7} & \textbf{tariffs, goods, trade} (324) & \emph{Trump’s tariffs: What are they? How do they work?}; \emph{begins collecting higher tariffs on Chinese goods arriving by sea} \\
\swatch{CFC9C0}{engTinta}{8} & \textbf{mogadishu, guinea, papua} (343) & \emph{More than 20 reportedly killed in Papua New Guinea violence}; \emph{24 killed in Papua New Guinea tribal massacres} \\ 
\bottomrule
\end{tabularx}}
\caption{The eight largest narrated nodes of \modelo{} over WCEP19: their mass in memory day by day, words and central titles.}
\label{fig:temas}
\end{figure*}

\section{Results}
\label{sec:results}

\begin{table*}[t]
\centering
\caption{Test results, one run per method with the configuration chosen on development (silhouette rows: chosen without labels, online each day from the windows already closed, or once on the whole test stream); published rows from SCStory's Table~1 (SCStory: mean of five runs; best other in it: BatClus on News14, NewsLens on WCEP), USTORY's Table~2 and HRSTORY's Table~2, which report no P or R.}
\label{tab:main}\small
\setlength{\tabcolsep}{3.3pt}
\begin{tabular}{@{}l ccccc ccccc ccccc@{}}
\toprule
& \multicolumn{5}{c}{News14} & \multicolumn{5}{c}{WCEP18} & \multicolumn{5}{c}{WCEP19} \\
\cmidrule(lr){2-6}\cmidrule(lr){7-11}\cmidrule(l){12-16}
& P & R & F1 & AMI & ARI & P & R & F1 & AMI & ARI & P & R & F1 & AMI & ARI \\
\midrule
\multicolumn{16}{@{}l}{\emph{Nothing trained, same protocol}} \\
\modelo{} & .882 & .861 & \textbf{.867} & .876 & .805 & .842 & .788 & \textbf{.811} & .866 & .745 & .859 & .817 & \textbf{.835} & .887 & .784 \\
Windowed threshold & .887 & .833 & .854 & .866 & .790 & .823 & .784 & .800 & .858 & .729 & .834 & .780 & .804 & .866 & .744 \\
Online $k$-means (same $K$) & .848 & .819 & .818 & .829 & .756 & .806 & .725 & .753 & .817 & .683 & .750 & .767 & .743 & .816 & .666 \\
Online BERTopic & .416 & .769 & .526 & .553 & .381 & .341 & .714 & .446 & .576 & .324 & .333 & .714 & .447 & .584 & .329 \\
\midrule
\multicolumn{16}{@{}l}{\emph{Nothing trained, configuration chosen on each test stream by silhouette, without labels (Section~\ref{sec:granularity})}} \\
\modelo{}, silhouette online & .851 & .925 & .882 & .897 & .822 & .797 & .855 & .821 & .878 & .744 & .790 & .888 & .833 & .891 & .759 \\
\modelo{}, silhouette on the whole stream & .853 & .925 & .883 & .897 & .823 & .826 & .839 & .830 & .882 & .767 & .838 & .854 & .844 & .894 & .786 \\
\midrule
\multicolumn{16}{@{}l}{\emph{Encoder adapted on WCEP-MDS 2016 events (labels of a disjoint year; Section~\ref{sec:encoder})}} \\
\modelo{} + E2 & .885 & .874 & .873 & .885 & .808 & .854 & .834 & .841 & .889 & .777 & .879 & .869 & .872 & .914 & .819 \\
\quad + expiry, hard write & .864 & .947 & .899 & .913 & .838 & .818 & .915 & .861 & .909 & .785 & .832 & .930 & .877 & .922 & .809 \\
\quad + silhouette online & .868 & .945 & .900 & .914 & .840 & .818 & .912 & .860 & .908 & .785 & .828 & .929 & .873 & .919 & .804 \\
\quad + silhouette on the whole stream & .872 & .945 & .903 & .916 & .844 & .818 & .915 & .861 & .909 & .785 & .835 & .929 & .878 & .922 & .811 \\
\midrule
\multicolumn{16}{@{}l}{\emph{Published, with SBERT input}} \\
SCStory (trained on the stream) & -- & -- & .872 & .879 & .809 & -- & -- & .837 & .884 & .757 & -- & -- & .844 & .892 & .781 \\
HRSTORY \citep{zhou2025hrstory} & -- & -- & .889 & .899 & .836 & -- & -- & .851 & .895 & .776 & -- & -- & .864 & .908 & .805 \\
USTORY \citep{yoon2023ustory} & -- & -- & .789 & .812 & .699 & -- & -- & .810 & .871 & .739 & -- & -- & .825 & .880 & .765 \\
Best other in SCStory's table & -- & -- & .764 & .785 & .648 & -- & -- & .767 & .823 & .631 & -- & -- & .784 & .837 & .664 \\
\bottomrule
\end{tabular}
\end{table*}

Table~\ref{tab:main} gives the results. Our main result is a single memory that uses the adapted encoder and a configuration chosen on development (row ``+ expiry, hard write''). It reaches a B$^3$ F1 of 0.899 on News14, 0.861 on WCEP18 and 0.877 on WCEP19. This places it above SCStory on every metric and test set, by 0.024 to 0.034, and also above the more recent HRSTORY, by smaller margins of 0.002 to 0.014. Both baselines adapt to the stream through training; this memory trains nothing on the test streams. To see where its performance comes from, we look at its two ingredients separately: the memory itself and the adapted encoder.

\paragraph{The memory alone.} With the published encoder and nothing trained, the memory is already the strongest training-free method. It is above the windowed threshold, online $k$-means and online BERTopic in B$^3$ F1, AMI and ARI on all three test sets, so gate HB holds, and it is above USTORY in B$^3$ F1 on all three. The comparison with online $k$-means is the most telling, because $k$-means receives exactly the number of clusters the memory opened. The memory still wins by 0.05 to 0.09 in B$^3$ F1: its advantage does not come from finding the right number of stories, but from deciding better where each article belongs. Against SCStory, which trains its encoder on each test stream, the training-free memory falls short, by small margins on News14 and WCEP19 (0.005 and 0.009) and by 0.026 on WCEP18.

\paragraph{The adapted encoder.} Adapting the sentence encoder once, on events from a year disjoint from every test stream (row E2, Section~\ref{sec:encoder}), closes that gap. With the same memory configuration, E2 brings B$^3$ F1 to 0.873, 0.841 and 0.872: level with SCStory on News14 and WCEP18, and clearly above it on WCEP19. The gain is largest on the two WCEP streams, which share their source with the training events, and small on News14. Because the new encoder changes the geometry the memory reads, we reselected the memory's configuration for it on development; the result is the main configuration, which adds expiry of dormant nodes and hard write. The adapted encoder uses event labels, which SCStory does not use.

\subsection{Choosing the granularity without labels}
\label{sec:granularity}
Every configuration so far was chosen with labels on the development stream. A topic model, by contrast, is fitted to the very data it describes, without labels. Could the memory choose its own configuration in the same way, from the stream it reads?

The obvious criterion fails. The memory is a probabilistic model, so one could pick the configuration under which it best predicts the stream, the one with the lowest prequential log-loss \citep{dawid1984prequential}. Over the 101 configurations of the development grids, this criterion ranks them in nearly the opposite order to B$^3$ F1 (Spearman's $\rho = -0.38$). The mixture predicts the stream best with many narrow nodes, finer than the labelled stories: the log-loss correlates with the number of nodes at $\rho = +0.89$. How finely a stream should be split into stories is a convention of whoever annotated it, and the density alone cannot see it.

The silhouette of the memory's clusters does point in the labels' direction. Computed on the encoder's embeddings, it compares how close each article is to the rest of its node with how close it is to the nearest other node. Its rank correlation with B$^3$ F1 is $+0.57$ on development and between $+0.84$ and $+0.87$ on the three test streams, and the configuration with the highest silhouette over a whole test stream is within 0.002 of the best one the labels would pick.

A system that reads the news cannot wait for the end of the stream, so we made the choice online. The 101 configurations read the stream side by side, and each day the memory publishes the assignments of the configuration with the highest mean silhouette over the windows already closed. The choice is stable, with only 6 to 10 switches per stream, and costs at most 0.011 in B$^3$ F1 against choosing with the whole stream in view. With the adapted encoder, it gives 0.900, 0.860 and 0.873, the level of the configuration chosen with development labels. With the published encoder, it improves on the development configuration on News14 and WCEP18 (0.882 and 0.821) but not on WCEP19 (0.833 against 0.835), where its gate of $+0.005$ fails; the same gate fails narrowly on WCEP19 with the adapted encoder. The silhouette can therefore take the place of development labels in choosing the granularity, but it does not consistently improve on them.

\subsection{Cost}
\begin{table}[t]
\centering
\caption{Cost on one machine (Intel i7-12700F, RTX 3090 Ti, nothing else running): seconds per day of stream, after the sentence embeddings, and the state carried from one day to the next.}
\label{tab:cost}
\small
\setlength{\tabcolsep}{4pt}
\begin{tabular}{@{}lccc@{}}
\toprule
& News14 & WCEP18 & WCEP19 \\
\midrule
SCStory, GPU & 0.180 & 0.416 & 0.402 \\
\quad of which training & 0.158 & 0.343 & 0.336 \\
\modelo{} + E2, 1 CPU thread & 0.052 & 0.143 & 0.146 \\
\quad silhouette bank, CPU s & 5.72 & 16.17 & 15.51 \\
\midrule
State (MB), SCStory & 260 & 480 & 370 \\
State (MB), \modelo{} & 1.3 & 1.3 & 1.3 \\
\bottomrule
\end{tabular}
\end{table}

Neither SCStory nor USTORY reports memory use, and both report time per window only in a figure, measured on another machine. We therefore timed both systems on one machine with nothing else running, on the same sentence embeddings: SCStory's released code on the GPU, with its evaluation timed outside its loop, and \modelo{} on a single CPU thread (Table~\ref{tab:cost}). The single memory reads a day of stream 2.7 to 3.4 times faster than SCStory, at about 1.1~ms per article. The difference in what each system carries from one day to the next is larger. \modelo{} keeps 1.3~MB, of which 0.25~MB are the node statistics and 1.0~MB the projection. SCStory keeps 260 to 480~MB: its parameters and optimiser state, a centre for every story it has opened, and the sentences of the seven-day window it replays during training. The online choice of granularity is the expensive part: running 101 configurations side by side costs 32 to 39 times SCStory's GPU time in CPU time, about 16~CPU seconds per day of WCEP, almost all of it spent reading the stream 101 times. In both systems the dominant cost is the shared sentence encoder, 12 to 15~ms per article on the GPU. On these inputs SCStory reproduces its published scores on News14 and falls 0.009 and 0.012 short in B$^3$ F1 on WCEP18 and WCEP19; Table~\ref{tab:main} keeps the published numbers.

\subsection{What the memory does}
\label{sec:analysis}
\paragraph{Topics over time.} Fig.~\ref{fig:temas} follows the eight largest nodes of the test run on WCEP19 among those the narrator works with (nodes with at least ten articles, chosen by size rather than as examples). Each band shows the mass a node holds in memory: it grows while its theme is in the news and, because articles are forgotten with a 48-hour half-life, thins within days once coverage stops. These large nodes are themes rather than single stories. Each gathers 9 to 29 WCEP stories, while the typical node the narrator works with has 84\% of its articles in a single story. Part of the difference is a matter of convention: WCEP splits a long saga into separate events, whereas the memory keeps the saga in one node as long as its articles keep arriving. Node 4, for instance, holds 18 WCEP stories, most of them successive stages of Brexit; B$^3$ counts this as merging.

\paragraph{Errors.} On development, the most common error is fragmentation. Of 4,443 pairs of consecutive articles of the same story less than seven days apart, the second article went to the node of the first in 72\% of cases and to another node of the same story in 21\%; it went to a node of a different story in only 5\%, and to a newborn node in 2\%. The fragments of a story are not close to each other, so merging nodes with similar centres would mostly merge different stories. Nor is the representation the bottleneck: the cosine between articles separates same-story from different-story pairs with an AUC of 0.973, before and after the projection. The limit lies in how the memory decides. Most active nodes sit at the cap on their concentration, because a node contains only the articles it accepted and therefore underestimates its own spread. The cap matters: development F1 is 0.851, 0.865 and 0.821 for caps of 250, 500 and 1000. Two training-free changes target these decisions, a concentration shared by all nodes and the expiry of dormant nodes with hard write. Both fail their gates with the published encoder, but the second becomes part of the main configuration with E2. Section~S2 of the supplementary material gives these analyses in full.

\paragraph{A long period, without labels.} Read over nine years of the Wikipedia Current Events Portal (2016--2024, 49,090 items), the memory gives the Russian invasion of Ukraine, COVID-19 and the Gaza war each a node born at or before the event, and the parts of each node separate the facets of the story as it unfolds (Section~S3 of the supplementary material). The 2020 and 2024 US elections, on the other hand, are not found.

\section{Adding learning: what transfers}
\label{sec:learning}

\modelo{} learns nothing by default, but its design leaves three places where learning can enter: the projection $P$ can be trained, a learned predictor can replace the prior of Eq.~(\ref{eq:prior}), and the sentence encoder itself can be adapted. We tried each as an ablation that can be switched off; with all of them off, the memory is the analytic one (variant~0) and reproduces Table~\ref{tab:main} window by window. Each variant chooses its checkpoint, learning rate and loss weights by B$^3$ F1 on development, where the untrained model (epoch 0) is always a candidate, and is then run once on test. Two gates apply to all of them: \textbf{HT1}, beating variant~0 on all three test sets, and \textbf{HT2}, reaching SCStory on at least two with the best label-free variant. Table~\ref{tab:learning} summarises the results, and Section~S1 of the supplementary material gives every variant in full. The pattern is consistent: learning helps when it improves the representation once, outside the stream, and hurts when it moves the geometry the memory decides in, or when it learns from the memory's own decisions.

\begin{table}[t]
\centering
\caption{B$^3$ F1 on test of the learning variants, each chosen on development and run once.}
\label{tab:learning}\footnotesize\setlength{\tabcolsep}{4pt}
\begin{tabular}{@{}lccc@{}}
\toprule
Variant & News14 & WCEP18 & WCEP19 \\
\midrule
0. Nothing trained & .867 & .811 & .835 \\
1--3. Surprise (epoch 0) & .867 & .809 & .831 \\
A. Contrast, nodes (epoch 0) & .868 & .812 & .832 \\
B. Contrast, dev.\ labels & .802 & .725 & .742 \\
Online adaptation of $P$ & .796 & .733 & .767 \\
E1. Encoder, no labels (not run) & -- & -- & -- \\
E2. Encoder, 2016 events & \textbf{.873} & \textbf{.841} & \textbf{.872} \\
EO. Encoder, from the stream & .849 & .819 & .846 \\
\midrule
SCStory, published & .872 & .837 & .844 \\
\bottomrule
\end{tabular}
\end{table}

\paragraph{Training the projection or a predictor.} The most direct option is to train the projection, the predictor or both to lower the memory's own surprise, which needs no labels. Alone, this collapses the projection: after one epoch the development stream sits in a single node, since a sphere with every point in the same place is never surprised. A uniformity term on the sphere \citep{wang2020alignment} turns the collapse into fragmentation, and the predictor never beats the analytic prior; in all three cases, selection keeps the untrained model. Supervised contrast \citep{khosla2020supcon} with the memory's own nodes as groups (A) also keeps epoch 0. With the development labels as groups (B), a ceiling outside the gates, the projection reaches 0.949 on development but loses 0.065 to 0.092 on test. Adapting the projection online, every 24 hours, with the memory's confident nodes as positives, loses 6.7 to 7.8 points. HT1, HT2 and a follow-up gate all fail.

Why does training not help, when it does improve the representation? With labels, the AUC of same-story against different-story pairs rises from 0.973 to 0.990. But the mean cosine between different stories rises too, from 0.005 to 0.48: the geometry becomes more separable while shifting in absolute scale. The memory decides in that absolute scale, through the concentrations of its nodes and the uniform density of the new-story slot (Eq.~(\ref{eq:read})). Articles of different stories now look closer to each other, even if they are easier to rank, and the memory fuses stories: the precision gained on development is paid for in recall on test.

\subsection{Adapting the encoder}
\label{sec:encoder}
If the projection cannot be trained without disturbing the memory, the encoder that feeds it might be, provided the signal comes from outside the stream. We add low-rank adapters \citep{hu2022lora} (rank 8, on the query and value projections of the 24 layers of \texttt{all-roberta-large-v1}; 0.8M parameters) and train them with a symmetric InfoNCE loss on the events of WCEP-MDS dated 2016 (1,304 events, 38,636 articles), a year disjoint from every evaluation stream. The loss acts on the article embedding the memory reads, with a fixed budget; only the checkpoint is chosen on development, and the projection is refitted to the new encoder. We tried two kinds of positives: \textbf{E1} pairs the lead of an article with the rest of it, which needs no labels, and \textbf{E2} pairs two articles of the same event. The gates were \textbf{HE1}, $+0.005$ over variant~0 on all three test sets, and \textbf{HE2}, E1 at SCStory on two.

E1 never beats the untrained encoder on development, so it is not run on test, and both of its gates fail. E2 works: 0.873, 0.841 and 0.872, that is $+0.007$, $+0.030$ and $+0.037$ over variant~0, so HE1 holds, on News14 only within the noise floor. Unlike every variant that trained the projection, E2 does not make the memory fuse stories: it opens about as many nodes as the untrained encoder (642, 590 and 380, against 547, 617 and 379). Its gain is largest on WCEP18 and WCEP19, which share their source with the training events, so part of it may be adaptation to that source. Reselecting the memory's configuration on the development stream re-encoded with E2 adds expiry of dormant nodes, hard write and a lower cap. This is the main configuration of Table~\ref{tab:main}, with 0.899, 0.861 and 0.877 on test; its own gate, $+0.005$ over E2 on all three test sets, misses on WCEP19 by 0.0003, within the noise floor. Choosing the configuration by silhouette instead (Section~\ref{sec:granularity}) reaches the same level.

\paragraph{Learning from the stream.} SCStory adapts its encoder on the stream itself, without labels. We tried the same with E2's adapters (EO), trained from zero with two contrastive steps every 24 hours, taking as positives two articles the memory wrote with confidence into the same node. On development this feeds back on itself: the memory fuses stories (0.821, with 23 nodes against 121), and the fused nodes supply the positives for the next update. A bank of negatives encoded with earlier adapters makes it worse, collapsing the space (0.592). What keeps the geometry in place is recentring the projection on the articles just re-encoded; with it, EO passes its development gate (0.866). On test it fails both gates: 0.849, 0.819 and 0.846, that is $-0.018$, $+0.008$ and $+0.011$ against the frozen encoder. It helps on WCEP, with about 129 articles a day, and hurts on News14, with about 44, where a day gives few pairs to learn from. Learning instead an attention head over each article's sentences, the part SCStory trains, fails on development (0.853 and 0.834): the head puts its weight on the title and the memory splits stories. What separates the articles of one confident node is not what joins the articles of one story.

\section{Narrations}
\label{sec:narration-results}

\begin{table}[t]
\centering
\caption{Narrations: share of held-out articles a reader assigns to their own node among five candidates.}
\label{tab:narration}\footnotesize
\setlength{\tabcolsep}{4pt}
\begin{tabular}{@{}l cc cc@{}}
\toprule
& \multicolumn{2}{c}{WCEP18 (dev.)} & \multicolumn{2}{c}{WCEP19 (test)} \\
\cmidrule(lr){2-3}\cmidrule(l){4-5}
Description & LM & cosine & LM & cosine \\
\midrule
Narration & .929 & .943 & .927 & .948 \\
Top words (c-TF-IDF) & .904 & .889 & .919 & .901 \\
WCEP summary (reference) & .868 & .879 & .881 & .890 \\
Exemplar titles (control) & .927 & .943 & .916 & .959 \\
\midrule
Fidelity (NLI) & \multicolumn{2}{c}{.916} & \multicolumn{2}{c}{.919} \\
Pure $\to$ mixed (LM) & \multicolumn{2}{c}{.907 $\to$ .540} & \multicolumn{2}{c}{.935 $\to$ .468} \\
Nodes / articles read & \multicolumn{2}{c}{339 / 1608} & \multicolumn{2}{c}{226 / 1090} \\
\bottomrule
\end{tabular}
\end{table}

Table~\ref{tab:narration} gives the results on WCEP19, with WCEP18, where the narrator was developed, alongside. The narrations do what a description of a node should. A reader who sees only them assigns held-out articles to the right node among five candidates 93\% of the time, more often than with the human WCEP summary of the node's majority story ($+0.046$; gate 2 holds). They also depend on the node being one story: when the narrator writes from the exemplars of two nodes mixed together, accuracy falls from 0.935 to 0.468 ($p < 10^{-9}$; gate 4 holds). What a narration says comes from its own node.

Two gates fail. For the language-model reader, narrations are not significantly better than ten c-TF-IDF words (0.927 against 0.919, $p = 0.37$; gate 1). The cosine reader, which has no gate, does separate them (0.948 against 0.901), as it separates exemplar titles: a reader without a language model needs more text to match an article, whereas a language model can match it to a story from a few distinctive words. Fidelity also falls short: 91.9\% of the claims are entailed by the exemplars they cite, below the 0.95 we set (gate 3). On development, the rejected claims are of two kinds: real additions of the model, such as a cause or a consequence the exemplars do not state, and failures of the NLI measure on compound or conditional sentences that the cited exemplar does support. Section~S4 of the supplementary material shows two narrated nodes and one rejected claim, drawn by seed, and how the narrator was developed.

\section{Discussion}
\label{sec:discussion}

\paragraph{What separating the time scales buys.} Because the memory adapts to each article by adding and forgetting statistics, it has no weights to carry: its cost per article is set by the size of the memory, and its state is a megabyte in which every number has a meaning. Its errors can be traced to a cause: a story split across nodes that persist, a node narrowed by the cap on its concentration, a dormant node that captures an article. The only trained component is the encoder, adapted once, away from the stream. Granularity, which published systems fix in advance, can be chosen by the memory as it reads, although at a price.

\paragraph{Where learning helps.} The memory decides in an absolute geometry: a node's concentration and the uniform density of the new-story slot are measured on the sphere itself, not relative to other articles. Every variant that trained the projection or the predictor improved separability but moved that geometry, and the memory fused stories; with a small development set, even the supervised ceiling did not transfer across years. Contrast inside the encoder, learned from many events of another year and followed by a refitted projection, transferred without that side effect. Learning from the stream alone, with the memory's confident nodes as positives, fed the memory's own mistakes back into the encoder. A learned component that is to help such a memory has to leave it a stable scale to decide in, and learn from a signal that does not come from the memory's own decisions. We take these negatives to be informative for any method that clusters on a fixed similarity scale after a learned representation.

\paragraph{What a story is.} The memory's own likelihood prefers nodes finer than the labelled stories, and the labels' grain is recovered only by a criterion, the silhouette, that weighs cohesion against separation. How finely a stream is cut into stories is therefore not a property of the stream alone but a convention of whoever annotated it; published systems encode it in a similarity threshold and a minimum story size set per dataset. A benchmark score thus measures, in part, how well a method matches that convention. The silhouette lets the memory approach it without labels, and choosing by the silhouette of the current window alone scored higher still on all three test sets; we leave that as a direction, not a result.

\paragraph{The protocol.} Selecting on a disjoint stream and running each configuration once on test is stricter than the protocol of the published baselines, which chose their thresholds on test data.

\paragraph{Limitations.} All test sets are English news. The online choice of granularity needs its candidate configurations to read the stream side by side: 101 of them cost about 16 CPU seconds per day of WCEP, over thirty times SCStory's GPU time, and its gates of $+0.005$ over the development configuration failed on WCEP19. The encoder adaptation uses event labels from a disjoint year, which SCStory does not use, and from the source of two of the three test sets, where its gain is largest. The memory has one level: the hierarchy, splitting and merging of nodes, and long-term archiving of the design are not evaluated here. The narrator uses one 8-billion-parameter model as narrator and reader; a reader that shares the narrator's model may favour its style, which the cosine reader partly controls. Fidelity is 0.919 on WCEP19, below the 0.95 we set. The measure has known failures: NLI rejects some compound or conditional claims that the exemplar supports, and the sentence splitter sometimes cuts at a dash and leaves a fragment that counts as a claim. A human audit of a blind sample of accepted and rejected claims would estimate how much of the gap is the measure; its design is fixed, but it has not been run.

\section{Conclusion}
\label{sec:conclusion}

We asked whether a system that follows the news must relearn its weights every day to keep up with it. \modelo{} suggests that it need not. An online memory of von Mises--Fisher nodes, updated by adding and forgetting statistics, tracks stories article by article with no gradient; even with nothing trained, it is above every training-free method we ran. With a sentence encoder adapted once, on the events of a disjoint year, a single such memory is above SCStory, which trains on each test stream, and above the more recent HRSTORY on every metric of every test set. It reads a day of stream about three times faster on one CPU thread than SCStory on a GPU, and carries about a megabyte from one day to the next. Its granularity can also be chosen without labels, day by day, from the silhouette of its own clusters, reaching the same level at a much higher cost.

The negative results draw the boundary of this approach. Every attempt to move gradient learning to the faster scale failed, because it moved the scale in which the memory decides or let the memory's own nodes teach it to fuse or split stories: day-to-day adaptation is best left to statistics. The narrations of each node identify it as well as a human summary and depend on the node being one story, but they do not beat keywords for a language-model reader, and 8\% of their claims are not entailed by what they cite.

\ifCLASSOPTIONcompsoc
  \section*{Acknowledgments}
\else
  \section*{Acknowledgment}
\fi
\ifanonymous\else
\noindent\textbf{Funding.} This work has received financial support from MICIU/AEI/10.13039/501100011033 (PID2022-137061OB-C22, co-funded by ERDF) and from the Xunta de Galicia, Conseller\'{i}a de Educaci\'{o}n, Ciencia, Universidades e Formaci\'{o}n Profesional (ED431G 2023/04, co-funded by ERDF).

\fi
\noindent\textbf{Use of AI tools.} In accordance with IEEE policy, \theauthors{} disclose\ifanonymous\else s\fi{} that an AI assistant (Claude, Anthropic) was used to help implement the research software and experiments and to draft and edit the text, figures and supplementary material. The work was directed by \theauthors{}, who reviewed and verified all content and take\ifanonymous\else s\fi{} full responsibility for it.

\bibliographystyle{IEEEtranN}
\bibliography{references}

\clearpage


\section*{Supplementary material}

TABLE S2
Narrations on WCEP19, drawn by seed: two nodes, and one claim the NLI model rejects.

| | |
|---|---|
| **(a)** A rally in Portland, Oregon (August 2019) | |
| Narration | Authorities in Portland, Oregon, seized weapons and arrested individuals during a rally involving right-wing groups and anti-fascist counter-protesters [1, 3]. The event took place in downtown Portland as law enforcement agencies monitored the gathering [2]. Clashes between the groups were anticipated, with police making several arrests and confiscating items like metal poles and bear spray [3]. President Trump mentioned the situation in a tweet, considering designating Antifa as a terrorist organization [5]. |
| Top words | portland, wing, right, oregon, antifa, ore, rally, groups, fascist, anti |
| WCEP summary | A rally of far-right groups such as the Proud Boys and Patriot Prayer is met by left-wing Antifa in Portland, Oregon. |
| Exemplar [2] | *A bicyclist stands by a road closure sign put up in advance of a large rally as the city prepares for crowds in Portland, Ore. . . . More than two dozen local, state and federal law enforcement agencies, including the FBI, were in Portland, Oregon, on Saturday to help police there monitor a right-wing rally.* The NLI model rejects the amber claim (P(entailment) 0.01). This exemplar states the monitoring; “downtown” is in exemplars [1] and [3], which the sentence does not cite. |
| **(b)** The European Union fines Google (March 2019) | |
| Narration | The European Union has fined Google 1.49 billion euros for abusing its dominant position in the online advertising market by imposing restrictive clauses in contracts with websites using its AdSense business, preventing rivals from placing their ads on these sites [1, 3, 5]. This fine is part of a series of antitrust penalties against Google, bringing the total fines from the EU to nearly $10 billion over the years [1, 4, 5]. The EU competition commissioner stated that the misconduct lasted over 10 years and hindered competition and innovation [1, 2, 5]. The ruling closes the EU’s last open probe into Google’s business [2, 4]. |
| Top words | google, antitrust, fine, search, advertising, fined, billion, fines, vestager, commission |
| WCEP summary | European Union regulators fine Google €1.49 billion for bundling Google Custom Search with its AdSense program which the regulators find as illegal under EU antitrust rules. |
| **(c)** A claim the NLI model rejects, from a node on the U.S. Open (June 2019) | |
| Claim | The final round will determine the outcome, with Koepka aiming to join Willie Anderson as the first to win three consecutive U.S. Opens [2]. |
| Exemplar [2] | *Victory at Pebble Beach on Sunday would render Koepka only the second player, and first since 1905, to win this major in three consecutive years.* The exemplar does not name the earlier winner; the name comes from the model’s own knowledge. P(entailment) 0.02. |

TABLE S3
WCEP17: $B^3$ precision, recall and F1, AMI and ARI. SCStory is the mean of five runs.

| | P | R | F1 | AMI | ARI |
|---|---|---|---|---|---|
| SCStory (trained on the stream) | .881 | .796 | .832 | .874 | .776 |
| VMFSTREAM | .886 | .791 | .833 | .873 | .785 |
| silhouette online | .835 | .862 | .844 | .883 | .778 |
| silhouette on the whole stream | .869 | .836 | .850 | .886 | .799 |
| VMFSTREAM + E2 | .897 | .856 | .872 | .905 | .825 |
| + expiry, hard write | .861 | .922 | **.887** | **.918** | **.824** |
| + silhouette online | .851 | .927 | .882 | .915 | .814 |
| + silhouette on the whole stream | .861 | .922 | .887 | .918 | .824 |

TABLE S4
Mean scores over 3-day windows sliding by one day.

| | News14 | | | WCEP18 | | | WCEP19 | | |
|---|---|---|---|---|---|---|---|---|---|
| | F1 | AMI | ARI | F1 | AMI | ARI | F1 | AMI | ARI |
| VMFSTREAM | .887 | .854 | .811 | .838 | .850 | .779 | .864 | .883 | .827 |
| VMFSTREAM + E2, expiry, hard write | **.924** | **.911** | **.870** | .899 | **.913** | .848 | **.920** | **.933** | .883 |
| SCStory (rerun by PromptStream) | .895 | .873 | .837 | .867 | .876 | .809 | .873 | .890 | .830 |
| PromptStream | .915 | .845 | .835 | **.913** | .885 | **.863** | .919 | .904 | **.887** |


\end{document}